\documentclass[11pt,letterpaper]{article}

\usepackage[margin=1in]{geometry}
\usepackage[T1]{fontenc}
\usepackage[utf8]{inputenc}
\usepackage{newtxtext}
\usepackage{newtxmath}
\usepackage{microtype}
\usepackage{graphicx}
\usepackage{amsmath}
\usepackage{setspace}
\usepackage{indentfirst}
\usepackage{titlesec}
\titlespacing*{\section}{0pt}{11pt plus 2pt minus 1pt}{4pt}
\titlespacing*{\subsection}{0pt}{9pt plus 2pt minus 1pt}{3pt}
\usepackage[font=small,labelfont=bf,labelsep=period,skip=6pt]{caption}
\usepackage[super,comma,sort&compress]{natbib}
\usepackage{natmove}
\makeatletter\AtBeginDocument{\def\NAT@super@kern{\kern0.4pt}}\makeatother

\usepackage[hidelinks,pdftitle={Tunnelling two-level systems in glasses arise locally without spatial geometry},pdfauthor={Hu Cang and Yuan Wang},pdfcreator={},pdfproducer={}]{hyperref}

\newcommand{\Eqs}{E_{\rm qs}}
\newcommand{\Ethr}{E_{\rm thr}}
\newcommand{\neff}{n_{\rm eff}}

\newcommand{\FigTwoCdata}{pooled over the three independent batches (188 glasses per family),}

\begin{document}

\begin{center}
{\LARGE\bfseries Tunnelling two-level systems in glasses arise locally without spatial geometry}\\[10pt]
{\large Hu Cang\textsuperscript{1,$\ast$} \& Yuan Wang\textsuperscript{2}}\\[5pt]
{\small \textsuperscript{1}Department of Developmental and Cell Biology, University of California, Irvine, Irvine, CA 92697, USA\\
\textsuperscript{2}The University of Hong Kong, Pokfulam Road, Hong Kong, China\\
\textsuperscript{$\ast$}e-mail: cangh@uci.edu}
\end{center}

\section*{Abstract}

Below $1$~K, diverse glasses scatter sound with nearly uniform strength through tunnelling two-level systems (TLS), defects that also limit superconducting qubits. Why this uniformity arises remains unresolved, with theories invoking spatial elastic interactions, cooperative regions, a marginal energy landscape or soft local cages. Here we separate these mechanisms in atomistic glasses by removing spatial geometry while keeping local cages. Without space, long-range dipolar fields vanish, yet TLS, their tunnelling statistics and experimental-scale bare longitudinal sound scattering persist. Restoring contact loops shifts this scattering far less than deeper equilibration, which lowers it about tenfold; higher marginality adds no defects at fixed soft-mode density. Together, these results show that bare acoustic scattering emerges locally from few-particle hops in soft, stable cages, with coupling set by per-particle stiffness and density by preparation. Decoupling TLS formation from spatial elasticity thus points to a preparation-controlled route toward low-loss amorphous materials for quantum devices.

\section*{Introduction}

Below $1$~K, silicate glasses, organic polymers and metallic glasses lose their chemical distinctions in thermal and acoustic measurements. Nearly every amorphous solid obeys the same anomalous laws for heat capacity, thermal conductivity and sound attenuation\cite{Pohl02}. For over fifty years, physicists have attributed these anomalies to tunnelling two-level systems (TLS): small groups of atoms that quantum-tunnel between two nearly degenerate local arrangements\cite{AHV72,Phillips72}. Today, the same defects are a dominant source of microwave loss and decoherence in superconducting qubits\cite{Muller19}. Understanding their microscopic origin is therefore both a fundamental puzzle and a practical materials problem.

The deepest mystery is quantitative. Across glasses that differ widely in bonding, density and stiffness, a low-temperature sound wave travels roughly $150$ wavelengths before a TLS scatters it\cite{FreemanAnderson86}. This scattering depends on the dimensionless tunnelling strength $C = \bar P\gamma^2/(\rho v^2)$. Here $\bar P$ is the TLS density per unit energy and volume, $\gamma$ is the deformation potential coupling a TLS to strain, and $\rho v^2$ is the elastic modulus for longitudinal ($l$) or transverse ($t$) sound. Individually, $\bar P$, $\gamma$ and $\rho v^2$ vary widely across materials. Yet their combination $C$ stays locked between $10^{-4}$ and $10^{-3}$ in nearly all amorphous solids\cite{Pohl02,BerretMeissner88}. As Yu and Leggett argued, this uniformity demands an explanation beyond the standard tunnelling model\cite{YuLeggett88}.

Four complementary theoretical perspectives have illuminated different aspects of TLS and the uniformity of $C$ (Fig.~\ref{fig:tests}a). First, dipolar interaction theories show how $1/r^3$ elastic strain fields in three-dimensional space couple bare defects collectively and renormalize them toward a universal low-energy spectrum\cite{YuLeggett88,BurinKagan96,VuralLeggett11,SchechterStamp13}. Second, mosaic theories connect low-temperature excitations directly to glass formation, viewing TLS as residual motions of cooperatively rearranging regions of size $\xi$ established on vitrification\cite{LubchenkoWolynes01}. Third, mean-field landscape theories demonstrate that rugged, marginally stable energy landscapes naturally host abundant low-energy double wells even without spatial geometry\cite{FPUZ15,FolenaUrbani22,Maimbourg24}. Fourth, soft-potential and local-cage theories trace each TLS to a localized anharmonic soft spot\cite{KKI83,Buchenau92}, with schematic mean-field models deriving local double wells and a narrow range of $C$ from frozen disorder\cite{KuhnHorstmann97,Kuhn03} and atomistic studies linking soft spots to quasi-localized vibrational modes\cite{LernerBouchbinder21}.

Each perspective captures important physics of amorphous solids. Pioneering schematic models without space already yielded local double wells with a narrow distribution of $C$\cite{KuhnHorstmann97,Kuhn03}, and Euclidean simulations connected universal TLS features to localized excitations\cite{HeuerSilbey96}. In three-dimensional glasses, however, spatial elasticity, cooperative packing, landscape marginality and soft local cages are all present simultaneously, making their individual contributions difficult to disentangle.

Modern atomistic simulations now identify double-well transition paths and compute microscopic strain couplings directly in particle glasses\cite{HeuerSilbey93,DamartRodney18,Khomenko20,Ciarella23,Mocanu23}. This capability offers a constructive way to isolate each physical ingredient by varying spatial geometry, landscape marginality and cage coordination independently. By removing three-dimensional space and then partly restoring it, we test whether an experimental-order bare $C$ already emerges from local cages prior to dipolar renormalization. We find that TLS persist without spatial geometry, follow the density of quasi-localized soft modes rather than landscape marginality, occupy soft yet mechanically stable cages, and involve localized hops of only a few particles, consistent with Ref.~\citenum{Ciarella23}.

\section*{Results}

\subsection*{Disentangling the origins of tunnelling defects}

\begin{figure}[t!]
\centering
\includegraphics[width=\textwidth]{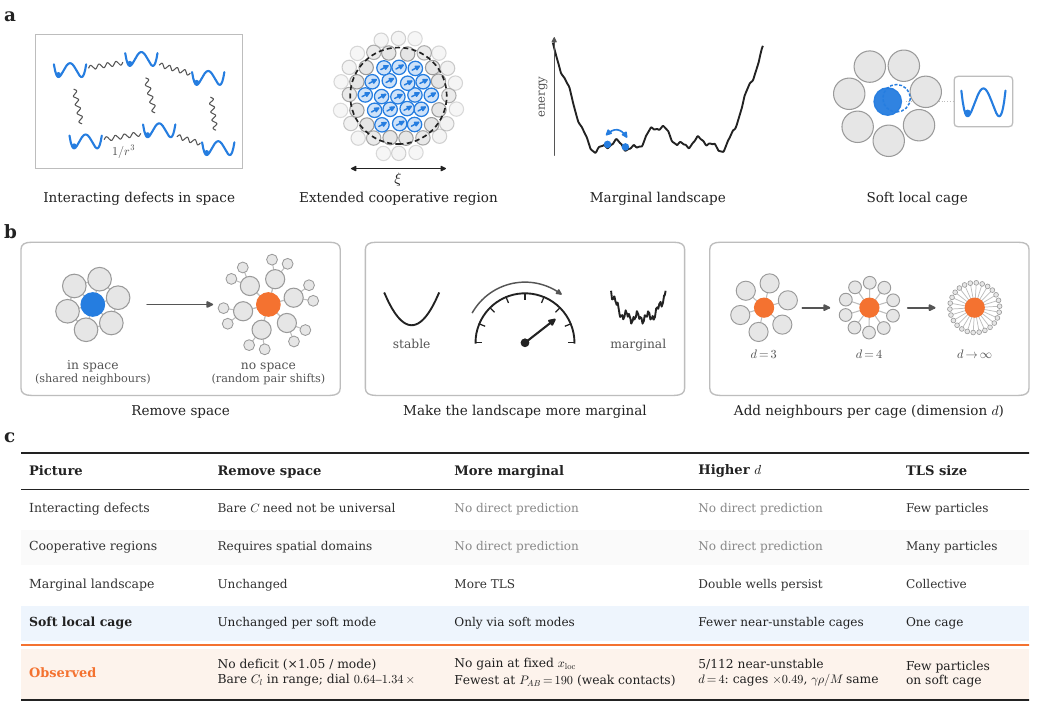}
\caption{\textbf{Disentangling proposed origins of tunnelling two-level systems.} \textbf{a}, Physical mechanisms proposed for TLS and the uniformity of $C$: interacting defects coupled by $1/r^3$ strain fields in space, spatially extended cooperative regions of size $\xi$, a marginally stable energy landscape, and soft local cages. \textbf{b}, Controlled perturbations in computer glasses: removing space via random pair shifts (Mari-Kurchan model), tuning the landscape from stable to marginal, and crowding each cage by raising the spatial dimension $d$. \textbf{c}, Expected signatures of each perspective alongside our observations for near-threshold TLS (Methods).}
\label{fig:tests}
\end{figure}

Varying one structural feature at a time clarifies how each physical ingredient contributes to TLS formation and sound coupling (Fig.~\ref{fig:tests}b,c). We therefore apply three controlled perturbations to computer glasses.

First, we remove spatial geometry (Fig.~\ref{fig:tests}b, left). In the Mari-Kurchan (MK) model\cite{MariKurchan11}, particles $i$ and $j$ interact through a shifted separation $|\mathbf r_i-\mathbf r_j-\mathbf A_{ij}|$, where each pair carries a fixed random offset $\mathbf A_{ij}$. Every particle keeps a physical cage of contacting neighbours under the same pair potential. Yet spatial geometry disappears: neighbours of a neighbour generically do not touch, making the contact network locally tree-like. Distances, $1/r^3$ static strain fields and extended spatial domains all vanish together. Meanwhile, the MK liquid and dynamical transition are exactly mean-field\cite{MariKurchan11}, its energy landscape is well characterized\cite{Nishikawa22}, and planting generates exact equilibrium glasses at any fictive temperature $T_f$. Comparing an MK glass with a matched Euclidean glass tests whether extended spatial domains are required to form TLS and whether bare $C$ already reaches the experimental range prior to $1/r^3$ renormalization (Fig.~\ref{fig:tests}c).

Second, we tune the energy landscape from smooth, stable basins toward rugged, marginal ones (Fig.~\ref{fig:tests}b, centre). We measure marginality with the clone index $P_{AB}$\cite{Scalliet17,Scalliet19}. We run thermal copies (clones) of a glass briefly, quench them to their nearest energy minima (inherent structures), and count the displaced coordinates between clones via $P_{AB}$. Clones of a stable glass return to nearly the same structure ($P_{AB}$ of a few), whereas clones of a marginal glass diverge collectively ($P_{AB}$ of tens to hundreds). Varying $P_{AB}$ tests whether a more marginal landscape enhances slow-tunnelling TLS beyond its effect on localized soft modes.

Third, we crowd each cage with more neighbours by raising the spatial dimension $d$ of the MK model at matched stability (Fig.~\ref{fig:tests}b, right). Approaching the $d\to\infty$ mean-field limit, cages gain independent contacts and soft modes become increasingly mean-field-like\cite{Charbonneau16}. Because localized soft modes and double wells can persist in mean-field models\cite{Bouchbinder21,FolenaUrbani22} while near-unstable single cages become rarer, raising $d$ distinguishes whether TLS require cages near mechanical instability or follow the soft-mode population. Fig.~\ref{fig:tests}c summarizes the expected signatures of all four perspectives across these perturbations alongside TLS size, providing a visual roadmap for our observations in the bottom row.

\subsection*{Building a matched glass without space}

To isolate space cleanly, we pair a three-dimensional Euclidean soft-sphere glass\cite{Ninarello17} with a space-free MK twin sharing the same pair potential. The Euclidean glass holds $N=1500$ polydisperse particles at density $\rho=1$, equilibrated by swap Monte Carlo at $T_f=0.070$. We plant the MK twin at $\rho=3.5$ and $T_f=0.443$, then compress it affinely to $\rho=4.5$ (Methods). Both glasses freeze at the same relative depth below their dynamical crossover, $T_f/T_x=0.67$, where $T_x$ is the Euclidean mode-coupling temperature and the relaxation-time-matched temperature for MK. Their contacts carry matching mechanical stress: median pre-stress is $0.039$ in Euclidean versus $0.038$ in MK, and median contact force is $0.91$ versus $0.87$ in units of pair energy $\epsilon$ and diameter $\sigma$ (Supplementary Note~1 and Table~S1).

Even when depth and contact stress match, the twin differs in two ways that our remaining tests isolate. Its tree-like network packs roughly twice as many contacts per cage, making it twice as stiff per particle ($M/\rho=51$ against $24$, where $M$ is the longitudinal modulus). Its landscape is also far more marginal: $P_{AB}$ rises from $3.1$ in the Euclidean glass to $99$ in the twin, and clones differ by $195$ particles displaced by $>0.1\sigma$ versus $1$ ($1$ to $3$) in the Euclidean glass (Supplementary Table~S1).

We run both families through the identical protocol (Methods). We explore each glass thermally at a matched hopping rate, quench snapshots to inherent structures, and compute minimum-energy paths for reversible pairs. We then solve the one-dimensional Schr\"odinger equation along each path. A double well is a strict TLS when its two lowest levels split by less than $\Ethr=2\pi\Lambda^2\approx0.7$~K, using the argon quantum parameter $\Lambda=\hbar/(\sigma\sqrt{m\epsilon})=0.0156$\cite{Khomenko20}.

Because the same local hop can recur while distant atoms sit in different backgrounds, we group transitions into \emph{distinct} double wells keyed by their glass and two largest movers. This deduplication complements earlier inherent-structure pair surveys in the same Euclidean model\cite{Khomenko20,Ciarella23} and avoids a bias between families with different background visit multiplicities (Supplementary Note~1). Because strict TLS are rare in $1500$-particle samples ($4$ Euclidean and $2$ MK in $94$ glasses each), we use a near-threshold statistic, S1, defined as distinct double wells with $\Eqs<3\Ethr$, for quantitative comparisons.

\subsection*{TLS persist without space}

\begin{figure}[t!]
\centering
\includegraphics[width=\textwidth]{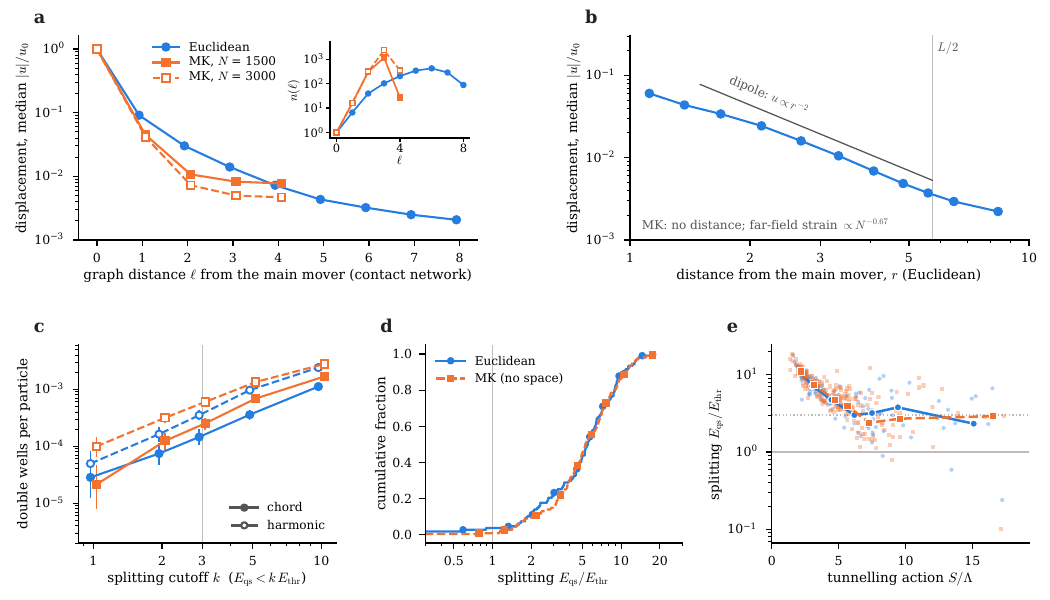}
\caption{\textbf{Tunnelling defects persist after spatial elasticity is removed} (blue circles, Euclidean; orange squares, MK). \textbf{a}, Median displacement $|u|$ relative to the main mover versus contact-network graph distance (MK at $N=1500$ and $3000$); inset, particles per shell. \textbf{b}, Euclidean far-field displacement versus distance $r$, with the elastic-dipole guide $r^{-2}$ (grey) and MK far-field strain scaling ($\propto N^{-0.67}$). \textbf{c}, Distinct double wells per particle with $\Eqs<k\Ethr$, \FigTwoCdata{} for chord (filled) and harmonic (open) path continuations (exact Poisson 95\% intervals; S1 is $k=3$). \textbf{d}, Cumulative splitting distribution of window double wells from the first two batches ($0.01\le V_b\le0.15\epsilon$, $|\Delta E|\le0.01\epsilon$). \textbf{e}, Splitting versus WKB action proxy $S=\delta\sqrt{2V_b}$ ($\delta$, mass-weighted path length) in units of $\Lambda$; lines show binned medians, and horizontal guides mark $\Eqs/\Ethr=1$ (solid) and $3$ (dotted).}
\label{fig:space}
\end{figure}

We first verify how removing space reshapes the elastic response around a hopping defect (Fig.~\ref{fig:space}a,b). Plotting median atomic displacement $|u|/u_0$ against contact-network graph distance $\ell$ from the main mover (Fig.~\ref{fig:space}a) reveals a sharp contrast. Whereas displacements in the Euclidean glass (blue circles) decay smoothly across eight contact shells, displacements in the MK twin (orange squares) drop across the first two shells ($\ell=1,2$) and then flatten completely. As the inset of Fig.~\ref{fig:space}a shows, the tree-like graph reaches most of the sample by $\ell=3$; doubling the MK system size from $N=1500$ (filled) to $3000$ (open) lowers this flat plateau and shrinks the core-normalized far-field strain at $\ell\ge3$ as $N^{-0.67}$ ($-0.91$ to $-0.51$), confirming a vanishing mean-field background with a peaked rather than scale-free strain distribution (Supplementary Note~1).

In three-dimensional space, by contrast, binning those same Euclidean displacements by real-space distance $r$ reveals a continuum elastic-dipole field (Fig.~\ref{fig:space}b): $|u|/u_0$ decays as $r^{-1.9}$ right along the $u\propto r^{-2}$ dipole guide up to half the box length $L/2$, and fitting a point force dipole recovers the microscopic deformation potential (median correlation $0.89$). Such dipoles interact through a $1/r^3$ quasistatic dipolar strain field in space to produce the scale-free coupling distribution $P(J)\propto J^{-2}$ central to dipolar theories\cite{YuLeggett88,BurinKagan96}. In the MK twin, several hundred graph neighbours still feel each hop, yet spatial distance and $1/r^3$ scale-free coupling are absent.

Removing space causes no deficit of near-threshold TLS (Fig.~\ref{fig:space}c). Plotting distinct double wells per particle with $\Eqs<k\Ethr$ as a function of the splitting cutoff $k$ from strict TLS ($k=1$) through S1 ($k=3$, vertical line) up to $k=10$ shows that the MK curves (orange squares) lie above the Euclidean curves (blue circles) at every cutoff from $k=1.5$ to $10$ in both chord (filled, solid) and harmonic (open, dashed) continuations, while at the strict threshold ($k=1$) the few chord counts agree within counting error ($8$ Euclidean, $6$ MK) and the harmonic counts again show no deficit ($14$ Euclidean, $28$ MK). Across the first two batches ($94$ versus $94$ glasses), the chord S1 ratio at $k=3$ is $1.38$ (95\% interval $0.79$--$2.43$). A third, independent batch of $94$ glasses per family yields $2.24$ ($1.23$--$4.22$) alone and agrees with the first two batches in both families (two-sided $p=0.35$ and $0.64$), giving a pooled ratio of $1.73$ ($1.16$--$2.61$; Supplementary Note~1).

This absence of deficit holds across all checks in Supplementary Table~S2. Harmonic continuation gives a pooled S1 ratio of $1.71$ ($1.32$--$2.21$; open symbols at $k=3$ in Fig.~\ref{fig:space}c), and scaling $\Lambda$ by each glass's contact energy gives $1.93$ ($1.31$--$2.88$). We find no deficit at any quantum parameter from $\Lambda=0.008$ to $0.03$, or at any fraction of exploration effort where the twin is less saturated. Adding spectator-mode zero-point energies to the asymmetry with complete path coverage also shows no deficit ($26$ against $26$; ratio $1.00$, interval $0.56$--$1.79$; Supplementary Note~1). Stricter deduplication, restricting to $\Delta_0\ge0.1\Ethr$, and recomputing candidates on independent string-method paths all leave the result unchanged.

The twin's larger count per particle matches its $1.65$-fold higher density of quasi-localized soft modes. Across all three batches, Euclidean and MK glasses host $0.26$ and $0.27$ near-threshold TLS per soft mode, giving a ratio of $1.05$ ($0.70$--$1.58$; $0.81$, interval $0.47$--$1.44$, in the first two batches). This links \emph{densities} rather than individual objects. Only $12\%$ of Euclidean and $27\%$ of MK near-threshold TLS project at least a tenth of their hop onto a localized harmonic soft mode, comparable to double wells far above threshold ($10\%$ and $23\%$; Supplementary Note~3). Consistent with earlier findings in Euclidean glasses\cite{Khomenko21}, anharmonic TLS hops are distinct from individual harmonic eigenmodes both with and without space, while sharing glass stability as a common origin.

Space alters local hop geometry while preserving quantum tunnelling statistics (Fig.~\ref{fig:space}d,e). In the barrier window, Euclidean hops are longer (median $\delta=0.40$ against $0.35$) and more often contain a closed contact loop ($27\%$ against $7.5\%$ in tree-like MK). Even though the twin holds twice as many window double wells per particle, the cumulative splitting distributions of Euclidean (solid blue) and MK (dashed orange) window double wells track each other closely across $\Eqs/\Ethr$ from below $k=1$ to $20$ (Fig.~\ref{fig:space}d). Plotting individual splittings $\Eqs/\Ethr$ against the dimensionless WKB action proxy $S/\Lambda$ with $S=\delta\sqrt{2V_b}$ explains why (Fig.~\ref{fig:space}e): scatter clouds and binned-median curves from both families follow a common curve that falls into the near-threshold range ($\Eqs<3\Ethr$, dotted line) near $S/\Lambda\approx 6$--$7$, with similar action distributions (median $S/\Lambda=4.5$ in Euclidean and $4.8$ in MK).

Even bare double wells give a longitudinal tunnelling strength $C_l$ of the experimental order, with or without space. Direct estimates of $\bar P$ and $\gamma$ (Methods) yield $C_l=(1.9\text{--}4.0)\times10^{-4}$ for the Euclidean glass, inside the $10^{-4}$ to $10^{-3}$ band of nearly all amorphous solids\cite{Pohl02,BerretMeissner88}. For the MK twin, we obtain $C_l=(0.7\text{--}1.1)\times10^{-3}$, at the band's upper edge (ranges span both continuations; Supplementary Note~2). Including spectator-mode zero-point energies keeps both glasses in this band, at $(1.0\text{--}2.6)\times10^{-4}$ and $(4.4\text{--}5.2)\times10^{-4}$ (Supplementary Note~1). These are bare values: static stresses from other defects enter each asymmetry, whereas resonant millikelvin TLS-TLS interactions are omitted.

With the window estimator (Supplementary Table~S3), the twin's $C_l$ is $3.8$-fold (chord) and $2.7$-fold (harmonic) larger than the Euclidean glass's. In $C_l = \bar P_N\langle\gamma_l^2\rangle/(M/\rho)$, its per-particle stiffness $M/\rho$ contributes a factor of $2.15$, dimensionless coupling $\bar\kappa=\langle\gamma_l^2\rangle/(M/\rho)^2$ differs by $1.00$ to $1.35$, and the window TLS density per particle $\bar P_N$ contributes $1.24$ to $1.31$, close to the S1 ratio of $1.38$ in the same $94$-glass sets. Across S1 defects, $\langle\gamma_l^2\rangle$ is $4.4$-fold larger, matching the $4.6$-fold ratio of $(M/\rho)^2$, so mean coupling in stiffness units $\gamma_l^2/(M/\rho)^2$ is likewise equal ($0.94$, interval $0.59$--$1.64$; Supplementary Note~2). Clamping versus relaxing the surroundings beyond the first contact shell shifts $\gamma$ by under $15\%$ in either glass, so the surroundings screen the coupling only weakly.

\subsection*{Higher clone index adds no TLS at fixed soft-mode density}

\begin{figure}[t!]
\centering
\includegraphics[width=\textwidth]{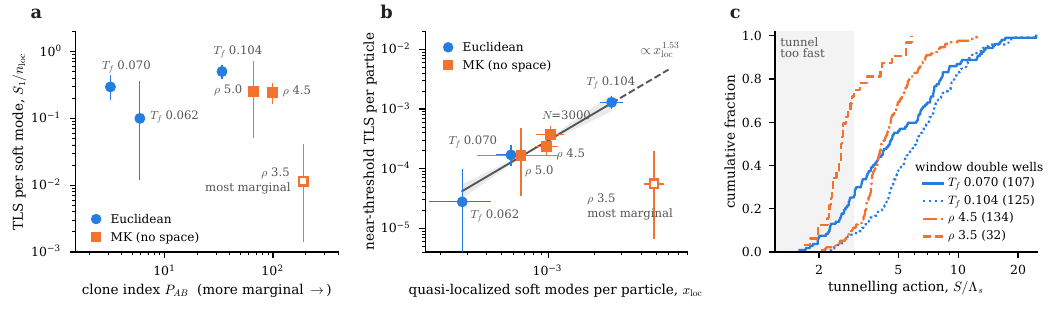}
\caption{\textbf{Higher landscape marginality adds no tunnelling defects at fixed soft-mode density} (blue, Euclidean at $T_f=0.062$, $0.070$, $0.104$; orange, MK at $\rho=3.5$, $4.5$, $5.0$; $T_f=0.070$ and $\rho=4.5$ show the first two batches, 94 glasses each). \textbf{a}, Near-threshold TLS per quasi-localized soft mode versus clone index $P_{AB}$ (exact Poisson 95\% intervals; the $N=3000$ twin lacks $P_{AB}$ and is omitted). \textbf{b}, Near-threshold TLS per particle versus soft-mode density $x_{\rm loc}$; line, empirical power-law fit $\propto x_{\rm loc}^{1.53}$ over the five stable glasses (band, 95\% exponent interval; dashed, extrapolation). \textbf{c}, Cumulative action distribution of double wells in the scaled barrier window (convention B) in units of $S/\Lambda_s$; shading marks fast-tunnelling double wells.}
\label{fig:marg}
\end{figure}

To separate marginality from space, we turn a stability dial across both families (Fig.~\ref{fig:marg}; Supplementary Note~3). We prepare Euclidean glasses at $T_f=0.062$, $0.070$ and $0.104$, and we leave MK glasses uncompressed as planted ($\rho=3.5$) or compress them to $\rho=4.5$ and $5.0$. Across these six glasses, the clone index $P_{AB}$ spans a sixtyfold range from $3$ to $190$.

Across the five mechanically stiffer glasses, sweeping marginality thirtyfold adds no TLS at fixed soft-mode density. Plotting near-threshold TLS per soft mode $S_1/n_{\rm loc}$ against $P_{AB}$ (Fig.~\ref{fig:marg}a) shows that all three Euclidean preparations (blue circles) and both compressed MK glasses ($\rho=5.0$ and $4.5$, filled orange squares) form a band between $0.1$ and $0.5$ from $P_{AB}=3$ to $99$ whose spread follows soft-mode density (Fig.~\ref{fig:marg}b) rather than $P_{AB}$. Plotting near-threshold TLS per particle directly against soft-mode density $x_{\rm loc}$ collapses all five stable glasses (along with the $N=3000$ twin) onto a single empirical power law, $S_1/N\propto x_{\rm loc}^{1.53}$ (grey line and 95\% confidence band in Fig.~\ref{fig:marg}b; interval $1.27$--$1.80$; Methods). At fixed soft-mode density, a thirtyfold rise in $P_{AB}$ adds no TLS ($S_1\propto x_{\rm loc}^\alpha P_{AB}^\beta$ with $\beta=-0.14$, 95\% interval $-0.30$ to $0.02$; Methods). Along the Euclidean dial alone, $x_{\rm loc}$ rises ninefold and S1 rises $47$-fold at nearly constant moduli\cite{Khomenko20}, while near-unstable single cages vary only $1.3$-fold ($2.9$-fold under an absolute $0.05\,M/\rho$ cutoff). TLS abundance therefore tracks quasi-localized soft modes rather than raw soft cages.

Uncompressed MK at $\rho=3.5$ ($P_{AB}=190$, open orange square in Fig.~\ref{fig:marg}a,b) illustrates what happens when contacts also become weak. It holds the highest soft-mode density of all and as many scaled-window double wells per particle as the twin, yet falls to $0.011$ TLS per soft mode in Fig.~\ref{fig:marg}a ($2$ near-threshold TLS among $36\,000$ particles) and sits roughly $60$ times below the dashed power-law extrapolation in Fig.~\ref{fig:marg}b. Although harmonic continuation with argon $\Lambda$ gives equal per-particle counts, per soft mode it holds fewer TLS than the twin in every convention (Supplementary Note~3).

The cumulative distribution of scaled tunnelling action $S/\Lambda_s$ across scaled-window double wells explains this drop (Fig.~\ref{fig:marg}c). Whereas the Euclidean ($T_f=0.070, 0.104$, blue curves) and MK twin ($\rho=4.5$, dash-dotted orange) distributions sit mainly to the right of the grey fast-tunnelling zone ($S/\Lambda_s<3$, containing only $8\%$ to $36\%$ of their wells), weak contacts at $\rho=3.5$ shorten hop lengths (median $\delta=0.27$ versus $0.36$ to $0.55$) and shift the dashed orange curve sharply leftward so that $72\%$ of its double wells pile up inside the fast-tunnelling regime, splitting too widely to remain near-threshold TLS.

\subsection*{TLS are local shear hops on soft cages}

\begin{figure}[t!]
\centering
\includegraphics[width=\textwidth]{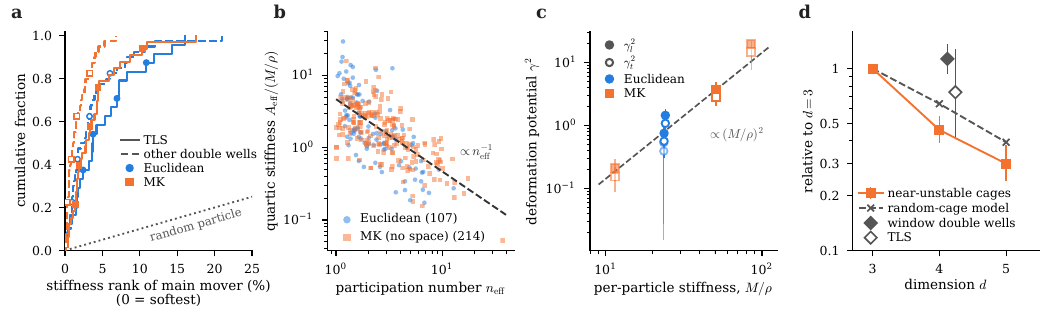}
\caption{\textbf{TLS are local shear hops on soft, stable cages.} \textbf{a}, Cumulative distribution of the main mover's relaxed local-stiffness rank ($0$, softest particle) for near-threshold TLS and 40 random other window double wells per family; dotted line, random particle. \textbf{b}, Scaled quartic stiffness of window double wells versus participation number; dashed line, $\propto\neff^{-1}$. \textbf{c}, Deformation potentials of near-threshold TLS versus per-particle longitudinal stiffness across all six glasses (medians and bootstrap 95\% intervals; filled, longitudinal; open, transverse); dashed line, $\propto(M/\rho)^2$. \textbf{d}, Fraction of near-unstable cages in MK glasses of dimension $d$ at matched stability relative to $d=3$, with the random-cage prediction (crosses). Diamonds: the $d=4$ glass built for the TLS count relative to the twin (96 glasses; 95\% intervals) for window double wells (filled) and near-threshold TLS in convention A (open).}
\label{fig:local}
\end{figure}

At the particle scale, a near-threshold TLS in either family is a compact hop that preferentially occupies a soft cage while coupling to sound on the scale of the glass-wide stiffness per particle. Ranking every double well's main mover by its relaxed single-particle stiffness from $0\%$ (softest non-rattler in the glass) to $100\%$ produces a steep cumulative rise near the origin (plotted across the softest $0\%$ to $25\%$ in Fig.~\ref{fig:local}a): solid curves for near-threshold TLS reach median ranks of $4\%$ in Euclidean (blue) and $3\%$ in MK (orange), far steeper than the dotted diagonal expected for a random particle ($50\%$), with fewer contacts than typical spheres (Supplementary Note~3). Other window double wells outside S1 (dashed curves in Fig.~\ref{fig:local}a) rise even more steeply at median ranks of $2.4\%$ and $1.1\%$. In our soft-sphere models, the hop involves only a few particles in both families (median $\neff=3.1$ and $3.3$)\cite{Ciarella23}.

Along the reaction coordinate $x$, these double wells follow the quartic potential $V(x)=-|k|x^2/2+Ax^4/4$, where $|k|$ is the barrier-top curvature along the path. Plotting the scaled quartic stiffness $A_{\rm eff}/(M/\rho)$ against participation number $\neff$ across all $107$ Euclidean (blue) and $214$ MK (orange) window double wells collapses both clouds onto the dashed $\neff^{-1}$ scaling line (Fig.~\ref{fig:local}b). Because $S=\sqrt{2}|k|^{3/2}/A$, slow-tunnelling TLS within the barrier window occupy a bounded window of path curvature $|k|$: paths that are too shallow tunnel too fast, whereas steeper paths exceed the barrier cutoff (Supplementary Note~3).

Across glasses, characteristic strain coupling follows the per-particle longitudinal stiffness $M/\rho$ rather than individual mover softness (Fig.~\ref{fig:local}c; within a glass, $\gamma_l^2$ is uncorrelated with the main mover's relative stiffness, Supplementary Note~2). Plotting median squared deformation potentials $\gamma_l^2$ (filled symbols) and $\gamma_t^2$ (open symbols) against $M/\rho$ across all six Euclidean and MK glasses shows both couplings tracking the dashed $(M/\rho)^2$ line over a $55$-fold range of $(M/\rho)^2$, with $\gamma^2/(M/\rho)^2$ remaining within a factor of three (whereas normalizing $\gamma_t^2$ by $(G/\rho)^2$ leaves a tenfold spread). Quantitatively, $\gamma_l$ is $4\%$ to $5\%$ of $M/\rho$ and grows with hop length. In this soft-sphere model, the close spacing between filled and open symbols ($\gamma_t^2/\gamma_l^2\approx0.74$, near $3/4$ for a traceless tensor) shows that each hop locally shears its cage rather than dilating it.

\subsection*{Tunnelling defects do not require near-unstable cages}

We next test whether TLS require cages on the verge of mechanical instability. Defining a near-unstable cage by relaxed local stiffness below one-tenth of the glass median, we find that the main mover meets this criterion in only $3$ of $57$ near-threshold TLS in the matched pair ($1$ Euclidean, $2$ MK) and $2$ of $55$ in the independent third batch. Pooled across all $112$ TLS, $4.5\%$ (95\% interval $1.5$--$10.1\%$) sit on a near-unstable cage, against $0.11\%$ to $0.24\%$ of all particles. This $20$- to $40$-fold enrichment reflects the fact that TLS occupy the softest few per cent of cages; nonetheless, near-instability is neither necessary nor typical, and the median main mover retains $0.31$ of the median particle stiffness (Supplementary Note~4).

Raising dimension $d$ suppresses near-unstable cages without removing soft modes (Fig.~\ref{fig:local}d). In uncompressed MK glasses at matched $T_f/T_x$ and contacts per dimension, the fraction of near-unstable cages relative to $d=3$ (filled orange squares in Fig.~\ref{fig:local}d) drops to $0.46$ ($0.39$--$0.55$) at $d=4$ and $0.30$ ($0.24$--$0.38$) at $d=5$, closely tracking the one-constant random-cage prediction (dashed crosses, within $1.4\times$). Repeating the twin's compressed recipe at $d=4$ ($96$ glasses, $144\,000$ particles; Supplementary Note~4) halves near-unstable cages to $0.49$ ($0.39$--$0.61$), while localized soft modes are $1.24$ ($0.98$--$1.56$) and window double wells (filled grey diamond in Fig.~\ref{fig:local}d) remain at $1.13$ ($0.94$--$1.36$) per particle. Near-threshold TLS per particle are $0.74$ ($0.42$--$1.29$, open diamond in Fig.~\ref{fig:local}d) in convention A and $0.85$ ($0.52$--$1.39$) in convention B, and their coupling $\gamma_l^2/(M/\rho)^2=2.0\times10^{-3}$ ($(1.4\text{--}2.4)\times10^{-3}$) lies inside the three-dimensional range.

\subsection*{Restoring contact loops changes structure, not coupling}

\begin{figure}[t!]
\centering
\includegraphics[width=\textwidth]{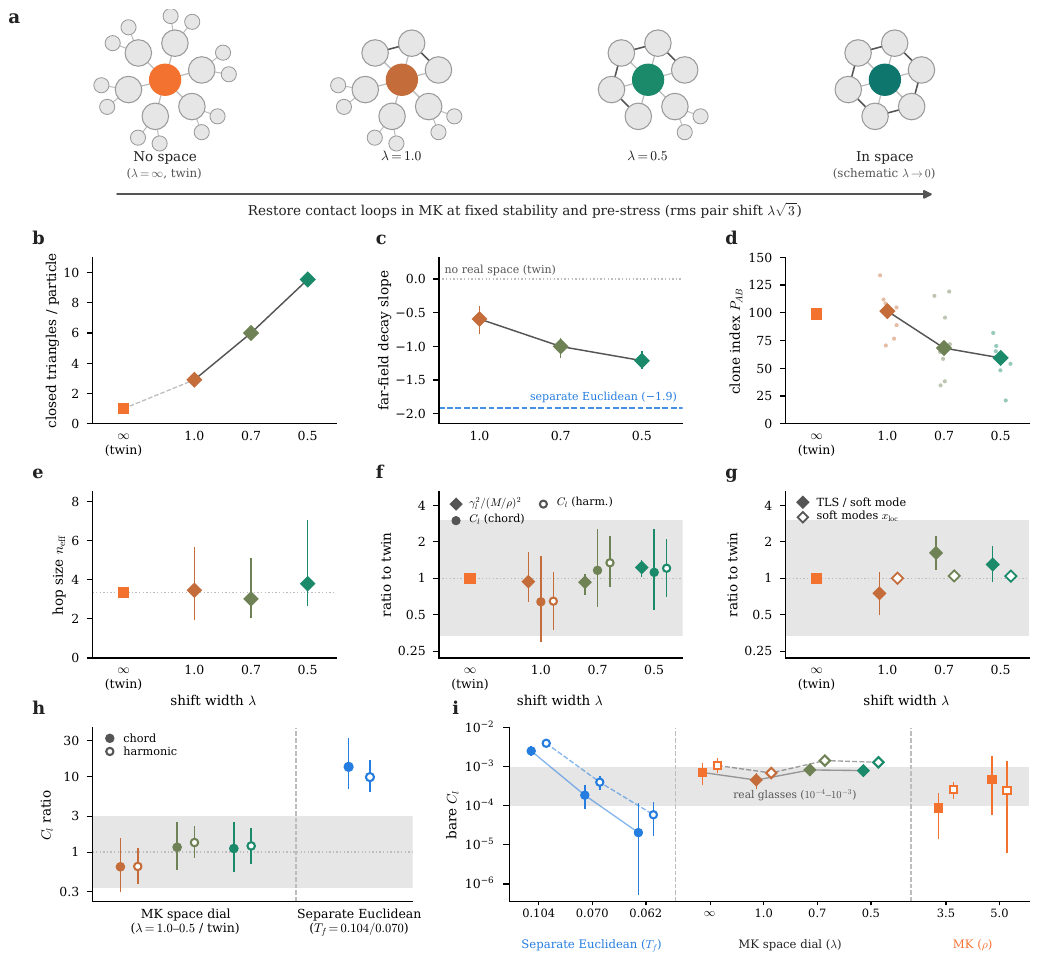}
\caption{\textbf{Restoring contact loops transforms structure but changes bare $C_l$ far less than preparation does} (orange square, twin $\lambda=\infty$; orange-to-teal diamonds and circles, finite-shift MK glasses, $141$ per $\lambda$, at matched stability and pre-stress; blue circles, separate polydisperse Euclidean glass). \textbf{a}, Gaussian pair shifts of width $\lambda$ per coordinate (rms pair shift $\lambda\sqrt3$) continuously restore contact loops as $\lambda$ falls toward a schematic $\lambda\to0$ spatial endpoint (teal). \textbf{b}, Closed contact triangles per particle in starting inherent structures. \textbf{c}, Median real-space far-field displacement decay slope of S1 hops (bars, interquartile range; dotted line, twin reference with no real space; blue dashed line, $-1.9$ slope of the separate Euclidean glass of Fig.~\ref{fig:space}b). \textbf{d}, Clone index $P_{AB}$ (median of 8 glasses; dots, individual glasses). \textbf{e}, S1 hop participation number $\neff$ (bars, interquartile range; dotted line, twin median). \textbf{f}, Median $\gamma_l^2/(M/\rho)^2$ of S1 double wells (diamonds) and $C_l$ (filled, chord; open, harmonic) relative to the twin (bootstrap 95\% intervals; grey band, factor of three around $1$). \textbf{g}, Near-threshold TLS per soft mode (exact 95\% intervals) and soft-mode density $x_{\rm loc}$ (open, referenced to the pooled twin value $9.36\times10^{-4}$) relative to the twin (grey band, factor of three around $1$). \textbf{h}, Contrast of $C_l$ ratios (same window estimator; filled, chord; open, harmonic; bootstrap 95\% intervals) when restoring contact loops along the MK $\lambda$ dial relative to the twin (left) versus changing preparation stability in the separate Euclidean glass between $T_f=0.104$ and $0.070$ (right, blue; grey band, factor of three around $1$). \textbf{i}, Absolute bare $C_l$ (filled, chord; open, harmonic; 95\% intervals) across all nine three-dimensional glasses: the separate Euclidean $T_f$ dial (left, blue), the MK $\lambda$ space dial at fixed stability (centre), and the MK compression points $\rho=3.5$ and $5.0$ (right, orange), shown against the $10^{-4}$--$10^{-3}$ range of real glasses (grey band).}
\label{fig:dial}
\end{figure}

Finally, to complement removing the dipole field in Fig.~\ref{fig:space}a,b, we restore spatial geometry step by step at fixed stability (Fig.~\ref{fig:dial}; Supplementary Note~5). Drawing pair shifts $\mathbf A_{ij}$ from a Gaussian of width $\lambda$ per coordinate sets an rms pair shift of $\lambda\sqrt3$\cite{MariKurchan11}. As illustrated in Fig.~\ref{fig:dial}a, lowering $\lambda$ from the tree-like space-free twin ($\lambda=\infty$, orange) through $\lambda=1.0$ and $0.5$ toward a schematic $\lambda\to0$ cage (teal) progressively reconnects shared neighbours into closed contact triangles. We prepared $141$ glasses at each of $\lambda=1.0$, $0.7$ and $0.5$, matched to the twin's relative thermal depth and contact pre-stress (Methods).

The top row of data panels tracks how spatial structure transforms along this dial (Fig.~\ref{fig:dial}b--d). Closed contact triangles per particle more than triple from $2.9$ at $\lambda=1.0$ to $9.5$ at $\lambda=0.5$, up from $1.0$ in the twin (Fig.~\ref{fig:dial}b). Real-space far-field displacement slopes of S1 hops depart steadily from the twin's space-free baseline (dotted line at $0$) and sharpen from $-0.59$ to $-1.00$ and $-1.21$ toward the $-1.9$ dipole law of the separate Euclidean glass from Fig.~\ref{fig:space}b (blue dashed line in Fig.~\ref{fig:dial}c). Concurrently, the clone marginality index $P_{AB}$ (individual glasses as dots, medians as diamonds in Fig.~\ref{fig:dial}d) drops nearly in half from $99$--$102$ to $59$.

By contrast, the middle row shows that point estimates of every local quantity setting the tunnelling strength stay within a factor of two of the space-free value (Fig.~\ref{fig:dial}e--g). Median S1 hop participation $\neff$ stays compact at $3$ to $4$ particles along the dotted twin median of $3.3$ (Fig.~\ref{fig:dial}e). Relative to the twin (with grey bands marking a factor of three around $1$), median S1 coupling $\gamma_l^2/(M/\rho)^2$ (diamonds in Fig.~\ref{fig:dial}f) stays at $0.93$--$1.23$, and $C_l$ point estimates remain at $0.64$--$1.34$ of the twin across chord ($0.64$, $1.16$ and $1.12$, filled circles; all 95\% intervals within $0.30$--$2.55$, Supplementary Table~S5) and harmonic ($0.65$, $1.34$ and $1.21$, open circles) continuations. Likewise, soft-mode density $x_{\rm loc}$ (open diamonds in Fig.~\ref{fig:dial}g) stays within $5\%$ of the twin and near-threshold TLS per soft mode (filled diamonds) remain at $0.75$--$1.62$, showing no decline as $P_{AB}$ drops.

The bottom row compares this weak dependence on contact loops with the effect of glass preparation, both relatively and on an absolute scale (Fig.~\ref{fig:dial}h,i). Whereas restoring contact loops along the MK $\lambda$ dial keeps $C_l$ ratios clustered inside the factor-three band ($0.64$--$1.34$, left of Fig.~\ref{fig:dial}h), changing freezing temperature in the separate Euclidean glass between $T_f=0.104$ and $0.070$ with the identical window estimator shifts $C_l$ $10$- to $14$-fold right above the band to $13.6$ ($6.9$--$32.4$, filled blue, chord) and $9.9$ ($6.3$--$16.5$, open blue, harmonic; Fig.~\ref{fig:dial}h, right). Plotting absolute bare $C_l$ across all nine three-dimensional glasses shows the same contrast (Fig.~\ref{fig:dial}i): the separate Euclidean stability dial crosses the shaded $10^{-4}$--$10^{-3}$ experimental band across two orders of magnitude ($2.5\times10^{-3}$ at $T_f=0.104$, $1.9\times10^{-4}$ at $0.070$, and $2.0\times10^{-5}$ at $0.062$, chord), whereas the twin and $\lambda$ dial sit flat at $(4.5\text{--}8.2)\times10^{-4}$ in chord and $(0.69\text{--}1.4)\times10^{-3}$ in harmonic (Supplementary Note~5).

\section*{Discussion}

Our targeted perturbations converge on a simple, local picture of low-temperature glass excitations. Across atomistic glasses with and without spatial geometry, a tunnelling two-level system is a compact rearrangement of a few particles\cite{Ciarella23} that preferentially occupies a soft, mechanically stable cage and follows a quartic double-well profile along its reaction coordinate. Its quantum splitting follows a single curve of tunnelling action across spatial regimes, its abundance tracks the density of quasi-localized soft modes set during glass formation\cite{Khomenko21}, and its characteristic deformation potential scales across glasses with the per-particle longitudinal stiffness $M/\rho$ (Fig.~\ref{fig:local}).

Finding that near-threshold TLS, their splitting statistics and an experimental-order bare $C_l$ all emerge without three-dimensional space, $1/r^3$ strain fields or extended cooperative domains provides particle-level support for local mean-field double-well theories such as K\"uhn and Horstmann's\cite{KuhnHorstmann97,Kuhn03}. In real amorphous solids, dipolar TLS-TLS interactions\cite{YuLeggett88,BurinKagan96,Rogge96,Lisenfeld15} govern coherent millikelvin dynamics and spectral diffusion, while marginal-landscape theory\cite{FPUZ15,FolenaUrbani22,Maimbourg24} captures the rich hierarchy of low-barrier rearrangements in mean-field regimes. Our results complement both frameworks by showing that slow-tunnelling defects and their experimental-order bare longitudinal sound scattering already arise from a frozen network of finite, stable cages prior to dipolar renormalization.

Factorizing $C_l = \bar\kappa\,\tilde p$ illuminates how stiffness scaling and defect density shape $C_l$ across glasses, separating coupling in per-particle stiffness units, $\bar\kappa = \langle\gamma_l^2\rangle/(M/\rho)^2$, from the TLS density in stiffness units, $\tilde p = \bar P_N\,M/\rho$ (Supplementary Note~2). Across all nine three-dimensional model glasses spanning space-free, finite-shift and Euclidean geometries, $\bar\kappa$ stays within a factor of two in chord ($(1.55\text{--}2.92)\times 10^{-3}$) and three in harmonic ($(0.68\text{--}2.01)\times 10^{-3}$). Experimental measurements across eight real glasses from silica to polystyrene span $(0.56\text{--}5.8)\times 10^{-3}$ once stiffness is expressed per network-forming unit or polymer monomer, overlapping our simulated range ($(0.20\text{--}5.8)\times 10^{-3}$ using the full $\mathrm{As_2S_3}$ formula; Supplementary Tables~S3 and~S4). Meanwhile, $\tilde p$ spans nearly two decades and accounts for $97\%$ (chord) and $80\%$ (harmonic) of the variance of $\ln C_l$ in the additive decomposition, following preparation stability more than spatial geometry (Fig.~\ref{fig:dial}h,i).

Because ordinary liquid-cooled glasses vitrify near a common relaxation timescale ($\sim 10^2$~s), we propose that $C$ is nearly uniform across materials for two complementary reasons: TLS couple to sound on a nearly fixed scale of the per-particle stiffness, while vitrification at comparable stability sets a comparable dimensionless TLS density $\tilde p$ in stiffness units. This picture is consistent with the local mean-field double wells of K\"uhn and Horstmann\cite{KuhnHorstmann97,Kuhn03} and shares with Lubchenko and Wolynes the idea that vitrification sets the defect scale\cite{LubchenkoWolynes01}, realized here through compact local hops rather than extended spatial domains. It predicts that chemically distinct glasses frozen at a common relaxation time share $\tilde p$ and $C_l$ within a small factor in chemical-unit normalization, and it is consistent with the finding that glasses formed far below the conventional glass transition fall below the canonical $10^{-4}$--$10^{-3}$ band, as observed in ultrastable vapour-deposited indomethacin films\cite{PerezCastaneda14} and high-temperature-grown amorphous silicon\cite{Queen13,Liu14} and seen in our deepest Euclidean glass at $T_f=0.062$ ($C_l=2.0\times 10^{-5}$ in chord, $n=1$, and $5.9\times 10^{-5}$ in harmonic, $n=7$; Fig.~\ref{fig:dial}i)\cite{Khomenko20}.

More broadly, bare acoustic scattering in our models follows the preparation-controlled TLS density far more than spatial geometry, which suggests an experimental test for low-loss amorphous solids\cite{Queen13,Liu14}. In vapour-deposited amorphous silicon, elevated growth temperature lowers mechanical loss over thirtyfold while reducing microwave dielectric loss by just over twofold\cite{MolinaRuiz21}, showing that acoustic and electric-dipole TLS need not track each other automatically. Extending our space-tuning framework to directional covalent networks\cite{Reinisch05,DamartRodney18} with atomic partial charges can identify which local rearrangements carry electric dipoles, testing when deeper equilibration suppresses mechanical and microwave TLS loss together in films of fixed composition to guide low-loss dielectrics for quantum technologies\cite{Muller19}.

\section*{Methods}

\textbf{Glass models.} All particles interact through the smooth repulsive soft-sphere potential of Ref.~\citenum{Ninarello17},
\begin{equation*}
\frac{v(r)}{\epsilon} = \left(\frac{\sigma_{ij}}{r}\right)^{12} + c_0 + c_2\left(\frac{r}{\sigma_{ij}}\right)^2 + c_4\left(\frac{r}{\sigma_{ij}}\right)^4 \qquad (r < x_c\sigma_{ij}),
\end{equation*}
and $v(r)=0$ beyond $x_c=1.25$. The coefficients $c_0=-28/x_c^{12}$, $c_2=48/x_c^{14}$ and $c_4=-21/x_c^{16}$ ensure that the energy, force and stiffness vanish continuously at the cutoff, and any pair within $x_c\sigma_{ij}$ defines a mechanical contact. Throughout, we express lengths in units of mean diameter $\sigma$, energies in $\epsilon$, masses in $m=1$, time in $\sigma(m/\epsilon)^{1/2}$ and temperature with $k_B=1$.

In the three-dimensional Euclidean glass, $N=1500$ spheres occupy a periodic cubic box at number density $\rho=1$. To suppress crystallization during deep supercooling, particle diameters follow $P(\sigma)\propto\sigma^{-3}$ on $(0.73,1.62)$ with non-additive pair diameters $\sigma_{ij}=\tfrac12(\sigma_i+\sigma_j)(1-0.2|\sigma_i-\sigma_j|)$. In the space-free Mari-Kurchan (MK) glass\cite{MariKurchan11}, $N=1500$ monodisperse spheres ($\sigma_{ij}=1$) interact through shifted pair separations, $E=\sum_{i<j}v(|\mathbf r_i-\mathbf r_j-\mathbf A_{ij}|)$, evaluated under minimum-image periodicity. Each pair carries a fixed random vector $\mathbf A_{ji}=-\mathbf A_{ij}$ drawn uniformly across the simulation box, preserving local cages while breaking spatial triangles and long-range elasticity.

\textbf{Sample preparation and matching.} We draw independent Euclidean equilibrium configurations from swap Monte Carlo trajectories\cite{Ninarello17} separated by at least two structural relaxation times: $94$ glasses at our matched reference temperature $T_f=0.070$ (plus an independent replication batch of $94$ glasses), $48$ more deeply supercooled glasses at $T_f=0.062$, and $36$ glasses at the mode-coupling crossover $T_f=0.104$. For the MK model, we generate exact equilibrium liquid configurations at any temperature $T_f$ by planting\cite{MariKurchan11}: we place particles uniformly in the box, draw each pair's shifted separation independently from $p(\mathbf s)\propto e^{-v(|\mathbf s|)/T_f}$, and assign $\mathbf A_{ij}=\mathbf r_i-\mathbf r_j-\mathbf s$, matching exact second-virial energies and pressures to $3\times 10^{-4}$.

To compare the two models at equal thermal depth, we define the dynamical crossover $T_x$ of each liquid as the temperature where its structural relaxation time matches that of the Euclidean liquid at $T_{\rm MCT}=0.104$\cite{Ninarello17}, yielding $T_x=0.658$ for MK at $\rho=3.5$. Planting MK glasses at $\rho=3.5$ and $T_f=0.443$ matches the relative depth $T_f/T_x=0.67$. Because uncompressed MK contacts carry lower mechanical pre-stress, defined as the median of $|v'(r)|/(rv''(r))$, we affinely compress the planted glasses in steps of $\Delta\rho=0.05$ to $\rho=4.5$ to build the matched MK twin ($94$ primary glasses, $94$ replication glasses, and $30$ larger glasses at $N=3000$). For the MK stability dial, we leave $24$ planted glasses uncompressed at $\rho=3.5$ and compress $12$ glasses to $\rho=5.0$.

To restore spatial geometry continuously at fixed stability, we replace uniform MK shifts with Gaussian shifts of variance $\lambda^2$ per coordinate\cite{MariKurchan11}, preparing $141$ glasses at each of $\lambda=1.0$, $0.7$ and $0.5$ (Supplementary Note~5 and Table~S5). Each set is planted by Monte Carlo at $\rho=3.5$ at the temperature matching the twin's relative depth below the liquid relaxation crossover, then compressed to $\rho=4.33$, $4.16$ and $3.82$ to match the twin's contact pre-stress. Soft-mode ratios along this dial reference the pooled twin value $x_{\rm loc}=9.36\times10^{-4}$ ($264$ modes across $188$ glasses). Before landscape exploration, every glass is cooled and aged for $1000$ time units, after which MK inherent-structure energies drift by less than $9\times10^{-5}$ per particle per decade. Elastic moduli $K=(C_{11}+2C_{12})/3$, $G=(C_{11}-C_{12}+3C_{44})/5$ and $M=K+4G/3$ follow from energy-minimized responses to $\pm10^{-5}$ affine strains, and the clone marginality index $P_{AB}=(\sum_{i\alpha}\delta r_{i\alpha}^2)^2/\sum_{i\alpha}\delta r_{i\alpha}^4$ is evaluated across four thermal clones evolved at $0.1\,T_x$ for $4\times10^4$ steps before quenching to inherent structures, excluding identical-minima pairs\cite{Scalliet17,Scalliet19} (Supplementary Table~S1).

\textbf{Landscape exploration and minimum-energy paths.} We sample low-barrier transitions in every glass using four independent molecular-dynamics replicas run for $1200$ cycles each. Every cycle evolves the system at constant temperature $T_{\rm exp}$ under a Bussi thermostat\cite{Bussi07} and quenches a copy via FIRE\cite{Bitzek06} until the maximum atomic force falls below $10^{-6}$. Rather than fixing $T_{\rm exp}/T_x$, we select $T_{\rm exp}$ so that roughly $20\%$ of quenches land in a new inherent structure ($T_{\rm exp}=0.030$, $0.040$ and $0.050$ in Euclidean at $T_f=0.104$, $0.070$ and $0.062$, where $0.050$ is the fallback yielding $13\%$; and $T_{\rm exp}=0.00118$, $0.022$ and $0.0644$ in MK at $\rho=3.5$, $4.5$ and $5.0$, where $\rho=3.5$ uses its lowest grid point, yielding $31\%$; Supplementary Note~1 and Table~S5), ensuring comparable transition sampling across models.

Whenever a replica hops back and forth between two consecutive inherent structures, we record a reversible pair. We compute minimum-energy paths for all reversible pairs with classical asymmetry $|\Delta E|<0.01$ and a random $10\%$ of larger-asymmetry pairs using $12$-image climbing-image nudged elastic bands\cite{Henkelman00a}, which reproduce $40$-image bands\cite{Khomenko20} with a median splitting ratio of $1.03$. Each converged single-barrier path defines a double-well recording characterized by its classical barrier $V_b$ measured from the lower minimum, its mass-weighted path length $\delta$, and its semiclassical WKB action proxy $S=\delta\sqrt{2V_b}$. Our barrier window selects recordings with $0.01\le V_b\le0.15$ and $|\Delta E|\le0.01$.

\textbf{Quantum tunnel splittings and defect deduplication.} Along the mass-weighted reaction coordinate $s$, we construct a smooth potential $V(s)$ by cubic Hermite interpolation of the image energies and tangential forces, and solve the one-dimensional Schr\"odinger equation $-\tfrac12\Lambda^2\psi''(s)+V(s)\psi(s)=E\psi(s)$ for the ground-state splitting $\Eqs=E_1-E_0$\cite{Khomenko20}, using the argon quantum parameter $\Lambda=0.0156$ (matching exact Razavy splittings\cite{Razavy80} within $5\times10^{-8}$). Because the wave function penetrates beyond the path endpoints, we continue $V(s)$ outwards either along the straight-line chord through the two minima (primary, following Refs.~\citenum{Khomenko20,Ciarella23}) or harmonically using the endpoint curvature, reporting both throughout. In convention B, we match effective quantumness across glasses of different contact energy $e_c=2e_{\rm IS}/z$ by setting $\Lambda_s=\Lambda(e_c/e_c^{\rm E})^{1/2}$ and scaling the barrier window by $e_c/e_c^{\rm E}$, which leaves $S/\Lambda_s$ invariant.

Because a single localized defect can flip repeatedly while distant regions of the glass occupy different minima, raw transition recordings overcount defects that sit in quieter or more frequently revisited backgrounds. We therefore group recordings into \emph{distinct} double wells keyed by the glass and the unordered pair of particles with the largest displacements, retaining each defect's lowest $\Eqs$ (Supplementary Note~1). Our near-threshold TLS statistic S1 counts distinct double wells with chord $\Eqs<3\Ethr$, where $\Ethr=2\pi\Lambda^2$.

\textbf{Deformation potentials and sound-scattering strength.} Macroscopic strain tilts a double well through the difference in microscopic virial tensors between its two minima, $\gamma_{ab}=\tfrac12(D^B_{ab}-D^A_{ab})$, where $D_{ab}=\sum_{\rm pairs}v'(r)r_ar_b/r$ uses shifted pair vectors in MK. Angular averaging over propagation and polarization directions in three dimensions gives $\gamma_l^2=((\mathrm{tr}\,\gamma)^2+2\gamma\!:\!\gamma)/15$ and $\gamma_t^2=(3\gamma\!:\!\gamma-(\mathrm{tr}\,\gamma)^2)/30$ (Supplementary Note~2).

To evaluate the per-particle TLS spectral density $\bar P_N$ in the standard tunnelling model, we extract each recording's tunnel splitting $\Delta_0=(\Eqs^2-\Delta^2)^{1/2}$ from its splitting $\Eqs$ and asymmetry $\Delta=|\Delta E|$, keeping only recordings with $\Eqs > |\Delta|$ so that $\Delta_0$ is real. Each distinct double well retains its recording with the smallest $\Delta_0$ before we apply the low-energy window $|\Delta|<3\Ethr$ and $0.1\Ethr\le\Delta_0<3\Ethr$. Counting $n$ qualifying distinct double wells across $N_g$ glasses yields $\bar P_N = n/(N N_g \cdot 6\Ethr\ln 30)$, from which $C_l=\bar P_N\langle\gamma_l^2\rangle/(M/\rho)$ and $C_t=\bar P_N\langle\gamma_t^2\rangle/(G/\rho)$. We test elastic screening by comparing $\gamma_{ab}$ when atoms outside the main mover and its first contact shell relax freely versus when they are held fixed. To characterize elastic far fields, we bin atomic displacements by contact-graph shell and, in Euclidean glasses, fit both a spatial power law ($1.5\le r\le4.5$) and an isotropic Kelvin point-dipole field summed over $27$ periodic images ($2\le r\le4.5$; Supplementary Note~1).

\textbf{Local cage stiffness, soft modes and higher dimensions.} To measure how strongly a particle's cage resists motion when the surrounding solid relaxes elastically, we remove rattlers iteratively and form the Schur complement $((H^+)_{ii})^{-1}$ of the Hessian $H$ onto particle $i$; its smallest eigenvalue defines the relaxed local stiffness $s_{\min}(i)$ with glass median $s_{\rm med}$ (distinct from the dimensionless coupling $\bar\kappa$ and path curvature $|k|$), and $F(\varepsilon)$ denotes the fraction of non-rattlers below $\varepsilon\,s_{\rm med}$. Along each double-well path, we also define the effective quartic coefficient $A_{\rm eff}=64V_b/\delta^4$ (Supplementary Note~3). Quasi-localized harmonic soft modes are eigenvectors of $H$ with Hessian eigenvalue $\lambda<0.01\lambda_{\rm med}$ and participation ratio $1/\sum_i|\mathbf e_i|^4\le150$, occurring at density $x_{\rm loc}$ per non-rattler. To test whether individual S1 hops coincide with these harmonic modes, we project each normalized S1 displacement vector $\mathbf u$ onto the localized soft-mode subspace $\{\boldsymbol\psi_k\}$ of its glass's starting inherent structure via $O_Q=\sum_k(\boldsymbol\psi_k\cdot\mathbf u)^2$, counting a hop as mode-hosted when $O_Q\ge0.1$ and comparing against high-splitting double wells with $\Eqs\ge10\Ethr$.

Finally, we generalized the entire simulation and analysis pipeline to $d$ spatial dimensions, verifying exact numerical agreement at $d=3$ (Supplementary Note~4). Across $d=3,4,5$, we compare cage stiffness distributions in $32$ uncompressed planted MK glasses per dimension at matched $T_f/T_x=0.67$ and contacts per dimension ($\rho=3.5, 3.08, 2.90$) against an isotropic random-cage model drawn from the measured pair-stiffness pool. For the four-dimensional TLS measurement, we planted $96$ MK glasses ($144\,000$ particles) at $\rho=3.08$ and $T_f/T_x=0.67$, compressed them in $20$ affine steps to $\rho=5.15$ to match the $d=3$ twin's contact pre-stress and median force, explored at hop-rate-matched $T_{\rm exp}=0.0611$, and evaluated couplings via $d$-dimensional spherical averages.

\textbf{Statistical analysis.} Uncertainties on count ratios give exact conditional (Clopper-Pearson) 95\% confidence intervals, and uncertainties on medians and $C_l$ ratios give bootstrap 95\% confidence intervals over $4000$ resamples of distinct double wells or glasses. The empirical soft-mode scaling in Fig.~\ref{fig:marg}b is obtained from a Poisson regression $S_1\sim{\rm Poisson}(n\,c\,x_{\rm loc}^\alpha)$ across the five stable dial glasses of total particle count $n$, yielding $\alpha=1.53$ (95\% profile-likelihood interval $1.27$--$1.80$, goodness-of-fit $p=0.30$). Adding landscape marginality in a two-variable fit $S_1\sim{\rm Poisson}(n\,c\,x_{\rm loc}^\alpha P_{AB}^\beta)$ across the same five glasses gives $\beta=-0.14$ (95\% profile-likelihood interval $-0.30$ to $0.02$, $\alpha=1.62$, likelihood-ratio $p=0.09$), showing no detectable positive contribution from $P_{AB}$ at fixed $x_{\rm loc}$.

\section*{Data and code availability}

All simulation and analysis code is provided as Supplementary Software (\texttt{supplementary\_code.zip}). All data supporting the findings of this study can be reproduced directly from the provided code and are available from the corresponding author upon reasonable request.

\section*{Acknowledgements and declarations}

\textbf{Acknowledgements.} This work was supported by the National Human Genome Research Institute of the National Institutes of Health under Award No. R01HG014004.

\textbf{Author contributions.} H.C. conceived the study, performed the simulations and data analyses, and wrote the initial manuscript. H.C. and Y.W. interpreted the results, developed the theoretical framework, and edited the manuscript.

\textbf{Competing interests.} The authors declare no competing interests.

\textbf{Additional information.} Supplementary information and code (\texttt{supplementary\_code.zip}) are available for this paper. Correspondence and requests for materials should be addressed to Hu Cang (\href{mailto:cangh@uci.edu}{cangh@uci.edu}).

\clearpage

\clearpage

\clearpage

\clearpage

\clearpage

\end{document}